# OptEvent:Quantifying Privacy and Assessing Privacy Leakage in Real-World Events

Fusheng Wu
Guizhou Provincial Key Laboratory of Economic System Simulation, Guizhou University of Finance and Economics, Guiyang 550025,China.

**Abstract：Privacy leakage during events is a major challenge in information security. To address this issue, this paper proposed a tree-based model to quantify the privacy of an event and assess its privacy leakage. The model decomposed an event into nodes that represent subevents, nested subevents, and leaf-level events, thereby constructing an event privacy tree. It then introduced a weighted privacy tree to dynamically quantify the privacy amount and privacy leakage of the event. An optimal tree representing the composition of the event was identified on the basis of these quantities. The resulting optimal tree structure was used to recommend modifications to the original composition of the event so that data sharing and privacy leakage were balanced. Publicly available data on two real-world events in China, namely bank cash withdrawal and outpatient visits, were collected through search engines such as Google, Bing, and Yahoo and were analyzed with the proposed model. The results showed that the privacy amount of the bank cash withdrawal event was 62.8618, with a minimum privacy leakage of 0.7537, whereas the corresponding values for the outpatient visit event were 459.7048 and 9.9715, respectively. These results demonstrated the feasibility and effectiveness of the proposed model in quantifying the privacy amount of an event and assessing its privacy leakage.**

**Keywords:Relative privacy quantity, absolute privacy quantity, optimal tree weight, event node, privacy amount, privacy leakage value.**

## I INTRODUCTION

From a sociological perspective and in light of the basic attributes of privacy, privacy has a distinctly relative nature. Specifically, regardless of its sensitivity, information held exclusively by an individual does not, in itself, constitute a privacy issue or pose a security risk of privacy leakage. However, once such information is accessed by others, potential risks of privacy leakage may arise. In other words, the private nature of information depends on the identity of the person accessing it and the context in which access occurs. Whether particular information is considered private and whether access to it constitutes privacy leakage must therefore be determined in relation to the specific parties and circumstances involved[1,2].

For example, a personal medical record does not raise issues of privacy protection or leakage in relation to the patient or the physicians responsible for diagnosis and treatment[3]. Although the record is not considered private with respect to the physicians involved in the patient’s care, it retains a clear private nature in relation to others. Thus, defining privacy is inherently a dynamic process: as the parties accessing the information and the context change, its private nature may become stronger, weaker, or even disappear entirely. Our contributions can be summarized as follows:

• Introducing tree structures and defining privacy trees and privacy graphs: In the real world, the composition of an event can be represented as a tree or a graph. If an event contains no repeated subevents, its composition can be represented as a tree; otherwise, it can be represented as a graph. Accordingly, to address event privacy quantification and privacy leakage assessment, we define privacy trees, privacy graphs, weighted privacy trees, and weighted privacy graphs. These definitions provide a theoretical foundation for quantifying the amount of privacy associated with an event and assessing its privacy leakage value.

•Proposing algorithms for privacy quantification and privacy leakage assessment: Based on the definition of an event’s privacy tree, the event’s basic composition structure (an n-ary privacy tree) is transformed into a binary privacy tree, a balanced binary privacy tree, and an optimal binary privacy tree, providing algorithms for computing the event’s privacy amount and privacy leakage value.

• Proposing formulas for computing privacy amount and privacy leakage values based on weighted privacy trees: Based on the definition of an event’s composition structure and the associated algorithms, weights are assigned to the privacy tree, and formulas are developed to compute its privacy amount and privacy leakage value. These formulas are used to calculate the privacy amount and privacy leakage value for different composition structures of the event, thereby dynamically determining these quantities as the event occurs. Based on a comparison of these values, recommendations are made for restructuring the event’s composition to balance the trade-off between data sharing and privacy leakage.

•Reconstructing the event’s composition structure based on the optimal tree: When an event’s composition structure is represented by an optimal tree, some non-leaf nodes are blank. These blank non-leaf nodes can be used to represent new subevents or nested subevents when reconstructing the event’s composition structure. Specifically, the event’s subevents and nested subevents are restructured according to the optimal tree to ensure that the risk of privacy leakage is minimized when the event occurs.

The remainder of this paper is organized as follows. Section 2 reviews related work. Section 3 develops the model and presents the basic definitions, theorems, and formulas for calculating the privacy amount and privacy leakage value of event $E$. Section 4 analyzes the privacy quantification of event $E$ and calculates its privacy amount and privacy leakage value after incorporating weights. Section 5 presents experiments on two different event composition structures: a tree structure, illustrated by a bank withdrawal event in China, and a graph structure, illustrated by an outpatient healthcare event in China. Section 6 discusses the privacy amount and privacy leakage value of event $E$. Finally, Section 7 concludes the paper and outlines future work.

## II RELATED WORK

Privacy protection [4] is an active area of research at the forefront of cybersecurity and has attracted considerable attention from both industry and academia [5]. Most research on privacy protection focuses on developing protection methods [6,7], whereas relatively few studies examine the relative nature of privacy or the attributes and characteristics of privacy leakage values. During the Web 2.0 era, online communities expanded rapidly, with increasingly frequent interactions and information sharing among users. These developments fostered greater openness and interaction among community members, including the sharing of information about personal preferences, identities, and interpersonal relationships. However, disclosing such personal information can also expose individuals to adverse, or even catastrophic, consequences. This gives rise to tensions between information openness and privacy, as well as between interaction and individual independence

How can a balance be struck between openly sharing information for the benefit of society and protecting information privacy? To address this question, the study in [8] argues that the relative nature of privacy is primarily reflected in the relationship between personal services (or social sharing) and privacy protection, as well as in the degree and scope of that relationship. On this basis, the study investigates privacy protection that accounts for the relative nature of privacy through social tagging. Using hierarchical clustering, it characterizes the hierarchical community structure of a tag network in terms of users’ preferences and the characteristics of information resources. The degree and scope of user preferences are determined and adjusted according to the network’s hierarchical community structure and relevant community partitioning parameters, such as the number of communities, $N$. Information resource characteristics are then disclosed according to users’ access permissions, thereby adjusting the trade-off between privacy protection and information access.

With the rapid proliferation of new platforms and growth in user numbers, the risk of privacy leakage continues to increase. Regarding the assessment of platform-level privacy leakage values, the study in [9] suggests using third-party privacy assessment tools. Among these tools, Digital-PASS [10] and SocialScore [11] are considered viable options for addressing increasingly serious privacy concerns on social media. In online social networks (OSNs), image sharing has become an integral part of everyday life. However, images shared online may reveal various types of sensitive information, thereby increasing the risk of privacy violations [12]. In response, the study in [13] identifies key attributes and categories of image privacy in OSNs and proposes a high-level privacy analysis framework based on the OSN image-sharing life cycle. The framework consists of three stages, each designed according to distinct privacy principles. Through this analysis, the study identifies three privacy boundaries: (i) the disclosure boundary, (ii) the identity boundary, and (iii) the spatiotemporal boundary. Social networks (SNs) have become mainstream online services through which users publish and share information.

However, much of this information is personal and sensitive, and its uncontrolled disclosure poses serious risks of privacy leakage. To address this issue, the study in [14] proposes several sharing protocols for exchanging sensitive information among social network (SN) users. An interaction is termed symbiotic if the best way for a participant to increase their own utility is to help other participants increase theirs. Such information exchanges are therefore self-enforcing and mutually beneficial for rational users.

Although users can access a range of services by sharing their location information online with location-based service providers, doing so may expose sensitive information about them. Existing privacy-preserving techniques for online scenarios, however, cannot adequately meet the privacy requirements associated with such sharing. To address this limitation, the study in [15] proposes a semantic-aware privacy-preserving mechanism for online location trajectory sharing. The mechanism draws on semantic-aware information theory to protect both data privacy and semantic privacy while preserving the utility of semantic-aware data [16].

The rapid adoption of the Internet of Things (IoT) has facilitated the interconnection of physical-world entities across diverse application domains, including intelligent driving, the Internet of Vehicles, smart homes, and facial recognition. However, these developments have also been accompanied by increasing risks of privacy leakage. Quantifying privacy leakage when an event occurs remains a major challenge in privacy protection. To protect sensitive inferences drawn from IoT-related data streams, the study in [17] introduces a novel paradigm. This approach transforms a data stream into two parallel sub-streams comprising minimal sufficient statistics and maximally uninformative statistics, respectively. The sparse sub-stream of minimal sufficient statistics can be protected through encryption, while the high-rate sub-stream of uninformative statistics provides perfect privacy with respect to the underlying inference task without requiring any additional protection.

In addressing the balance between information queries and privacy protection, the study in [18] advances research on reconciling security and privacy in genomic range queries. Specifically, it develops a technique for establishing a secure and private genomic range query protocol between genomic testing devices and individual users, thereby reconciling security and privacy requirements in genomic testing. The proposed technique ensures the authenticity and integrity of the genomic material supplied by users while preserving its privacy by disclosing only the minimum amount of genomic material necessary.

Although these privacy-preserving methods can ensure data confidentiality and integrity, their role in safeguarding content privacy in critical applications, such as military and healthcare systems, remains limited [19]. To address this limitation, the study in [20,21] proposes PRIDN, a privacy-preserving data-sharing scheme for Named Data Networking (NDN), which combines proxy re-encryption with a symmetric-key mechanism to protect both content and names[22,23].

## III MODEL FORMULATION

The relative nature of event privacy stems from how data subjects dynamically perceive and classify information and assess its sensitivity in different contexts. When data subjects disclose or share information, the privacy attributes of that information depend not only on the identity characteristics of its recipients but also on the specific context in which it is situated. Accordingly, this study examines the privacy quantity and privacy leakage value of an event from the perspectives of both the relative and absolute nature of privacy.

### *A.Definitions of Absolute and Relative Privacy*

Given the social nature of privacy, information privacy can be classified into absolute privacy and relative privacy. This study provides the following basic definitions.

**Definition 1 Degree of privacy disclosure** refers to the number of times information appears in public settings (e.g., on the Internet, in public places, or in public documents). It is denoted by the symbol $\aleph$ in this paper.

**Definition 2 Absolute privacy** refers to information that an entity inherently possesses and that has digital or biological attributes. Such information is legally prohibited from being publicly shared and is inherently resistant to attacks (e.g., birthday attacks and brute-force search). Examples include identity card numbers, various financial passwords, fingerprints, and irises.

**Definition 3 Relative privacy** refers to the privacy status of an entity’s information that is dynamically determined by the context, the recipient, and tthe degree of privacy disclosure, provided that the information has the potential to be publicly accessible (e.g., on the Internet, through the media, or as part of public documents). For example, an identity card number is not considered private with respect to the household registration police officer or security department processing the identity card application; similarly, a patient’s medical records are not considered private with respect to the doctor or hospital.

### *B.Constructing a Privacy Tree*

In the real world, an event consists of subevents, their constituent subevents, and leaf events. For example, under normal circumstances, a bank cash withdrawal requires two pieces of information: bank card information and a withdrawal password. The bank card information, in turn, consists of leaf events such as the card number, expiration date, card issuer, and currency type. In this paper, we construct a privacy tree based on the hierarchical structure of an event, including its subevents, their constituent subevents, and leaf events. The construction procedure is as follows:

**1)Privacy Tree**

**Definition 4. A privacy tree** refers to a tree whose nodes represent an event’s subevents, their constituent subevents, and leaf events, and is denoted by T.

Let $E_i$ denote the subevent nodes of event $E$, $E_{ij}$ denote the constituent subevent nodes of $E_i$, and $v_i$ denote the terminal leaf-event nodes. In the privacy tree, $E_i$ and $E_{ij}$ are referred to as non-leaf nodes, whereas $v_i$ are referred to as leaf nodes. If the tree for event $E$ has only two levels, its $n$-ary tree representation is $E(v_1, \ldots, v_i, \ldots, v_n)$, as shown in Fig.1. Here, $i, j, n \in \mathbb{N}$.

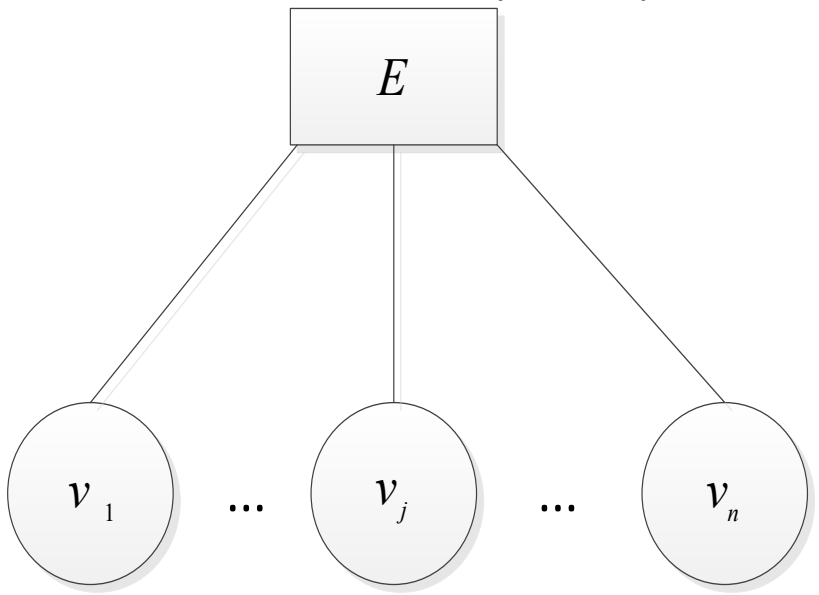

Fig.1. A two-level $n$-ary privacy tree

In the real world, events typically comprise multiple subevent nodes, their constituent subevent nodes, and leaf-event nodes, forming a multilevel tree structure. In this paper, a privacy tree composed of these nodes is referred to as a multilevel $n$-ary privacy tree, as shown in Fig.2.

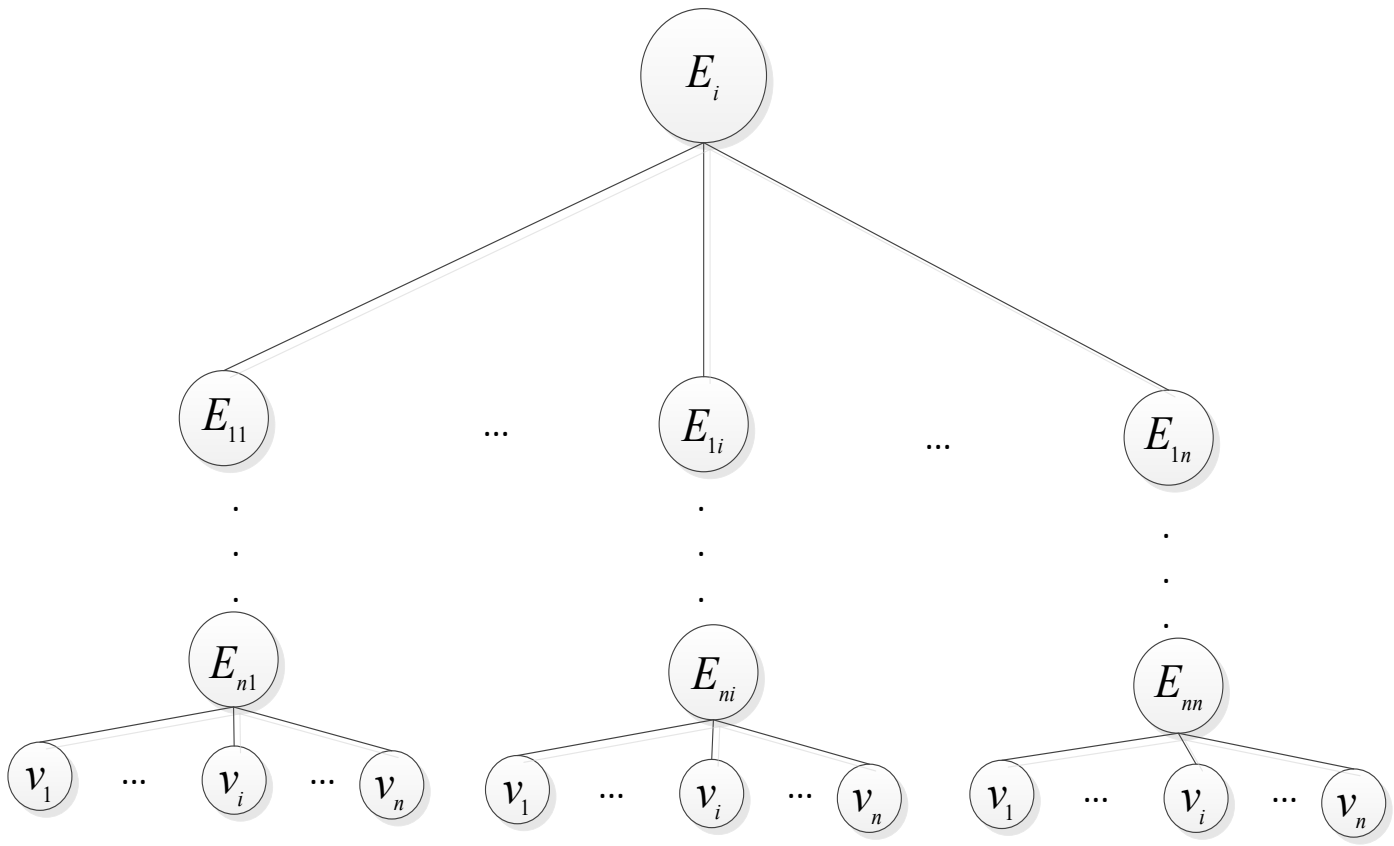

Fig.2. A multilevel $n$-ary privacy tree

## 2). Privacy Graph

In practice, when an event contains repeated subevent nodes, sub-subevent nodes, or leaf-event nodes, its composition takes the form of a graph.

**Definition 5. A privacy graph** refers to a graph $G$ constructed by connecting repeated subevent nodes, sub-subevent nodes, or leaf-event nodes within an event $E$ using dashed lines, as shown in Figure 3.

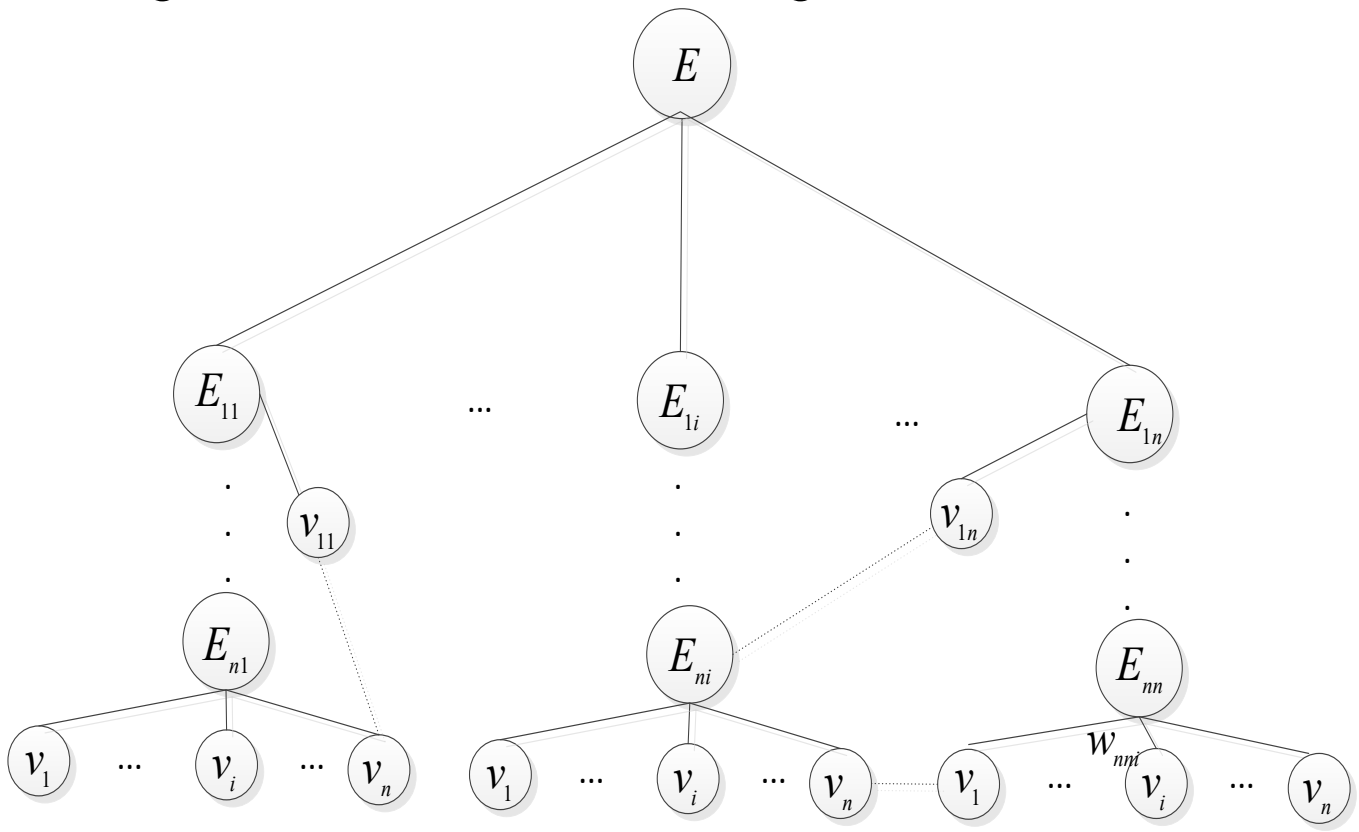

Fig.3. Privacy graph of event $E$

To clarify the construction process for privacy trees and privacy graphs, this paper presents an algorithm for constructing $n$-ary privacy trees and privacy graphs, as shown **in Algorithm 1.**

| Algorithm 1: Constructing a privacy tree $T$ or a privacy graph $G$ |
| --- |
| 1 Input: Event $E$; non-leaf nodes, including subevent nodes $E_i$ and sub-subevent nodes $E_{ij}$; and leaf-event nodes (leaf nodes) $v_i$. |
| 2 Output: A privacy tree $T$ or a privacy graph $G$. |
| 3 Begin |
| 4 Assign： $E \leftarrow \{E_1(E_{11}, \ldots, E_{1i}, \ldots, E_{1n}), \ldots, E_i(E_{i1}, \ldots, E_{ii}, \ldots, E_{in})\}$;<br>$v \leftarrow \{v_1, \ldots, v_i, \ldots, v_j, \ldots, v_n\}$ 。 |
| 5 Input $\{E, v\}$ |
| 6 If $(E \&\& v != \emptyset)$ |
| 7 While($i <= n$){ |
| 8 Search($\{v_i\}$) ; |
| 9 if( $(v_i != v_j) \&\& (E_i != E_j)$){ |
| 10 Build($T$); |
| 11 } else |
| 12 Build($G$); |
| 13 $i++$; |
| 14 }while// |
| 15 If// |
| 16 End// |

**Algorithm description:** Take non-leaf nodes, including event $E$, subevents $E_i$, and sub-subevents $E_{ij}$, together with leaf event nodes $v_i$, as input. Call the function $\text{Search}$to traverse $E$and $v$, and use the function $\text{Build}$to construct a privacy tree $T$or a privacy graph $G$. If $E_i = E_j$or $v_i = v_j$, the resulting event structure is a privacy graph.

## *C. The Absolute and Relative of Privacy*

Information has different privacy attributes in different contexts, indicating that its privacy during information exchange is relative rather than absolute. For example, information about a patient’s illness is generally not considered private with respect to the patient, the treating physician, or other individuals present in the consultation room during diagnosis; however, it constitutes sensitive private information with respect to anyone else. This paper examines the privacy properties of two distinct event structures—the privacy tree $T$ and the privacy graph $G$—and discusses how to quantify event privacy in each structure.

### 1). Absoluteness and Relativity of Event Privacy in Tree Structures

**Definition 6. The absolute privacy measure** is the sum of the privacy values of all leaf event nodes in a privacy tree that satisfy the definition of absolute privacy. Based on the characteristics of the tree structure, subevent nodes and sub-subevent nodes are hereafter collectively referred to as non-leaf nodes, while leaf event nodes are referred to as leaf nodes..

According to the definition of absolute privacy, the information in a leaf node is composed of characters from a subset of the specified character set. Therefore, the absolute privacy measure of the leaf node equals the probability of randomly selecting its information from that character set. Let $||\theta||$denote the size of the specified character set and $||\eta||$denote the number of characters in the leaf node’s information. Then, the absolute privacy measure of the $i$th leaf node is given by:

$$p_{ai} = |\lg \frac{1}{||\theta_i||^{||\eta||}}| \tag{1}$$

Let $||\theta||$denote the size of the specified character set and $||\eta||$the number of characters in the information associated with a leaf node. If each character is selected independently and with equal probability from this set, the absolute privacy measure of the $i$th leaf node is given by $p_{ai} = |\lg \frac{1}{||\theta||^{||\eta||}}$ . As $||\eta|| \to 1$, $p_{ai} = |\lg \frac{1}{||\theta_i||}|$, and its magnitude depends on the size$||\theta||$of the character set corresponding to the entity’s inherent digital or biological attribute information. When $||\theta|| > 1$ and$||\eta|| \to \infty$, $p_{ai} \to 0$, indicating that the privacy of the $i$th leaf node tends to disappear. If event $E$is jointly represented by $n$leaf nodes and the privacy of all these nodes has been compromised, then the privacy of event $E$is completely compromised once the disclosure extends to the $n$th leaf node, that is, when $i = n$. Here, $p_{ai}$denotes the absolute privacy measure of the $i$th leaf node.

For example, in a bank withdrawal scenario in China, suppose that the withdrawal PIN consists of six digits, each selected independently and with equal probability from the ten Arabic numerals, $0$ through $9$. Then $||\theta|| = 10$ and$||\eta|| = 6$, and the absolute privacy measure of the withdrawal PIN is $|\lg \frac{1}{||10||^{||6||}}| = 10^{-6}$.

According to Definition 6, the absolute privacy measure of event $E$in the privacy tree is given by：

$$P_a = \sum_{i=1}^{n} p_{ai} \tag{2}$$

where $P_a$denotes the absolute privacy measure of event $E$.

**Definition 7.** The relative privacy measure is the sum of the privacy values of all leaf nodes in the privacy tree that satisfy the definition of relative privacy.

According to Definition 7, the relative privacy measure of a leaf node is related to the degree of public availability of its information, denoted by $\aleph$. Thus, the relative privacy measure of the $i$th leaf node is given by:

$$p_{ri} = |\lg(\frac{1}{\aleph_i})| \tag{3}$$

Here, $p_{ri}$ denotes the relative privacy measure of the $i$ th leaf node. As $\aleph \to 1$ , this measure is given by $p_{ri} = \lim_{\aleph \to 1} \sum_{i=1}^{n} \left|\lg\left(\frac{1}{\aleph_i}\right)\right| = \left|\lg\left(\frac{1}{\aleph_i}\right)\right|$. Conversely, as $\aleph \to \infty$ , the relative privacy measure of the leaf node is given by $p_{ri} = \lim_{\aleph \to 1} \sum_{i=1}^{n} |\lg\left(\frac{1}{\aleph_i}\right)| = 0$ When $i = n$, the privacy of event $E$is completely compromised, leaving no privacy associated with the occurrence of event $E$.

According to Definition 7, the relative privacy measure of the privacy tree is given by

$$P_r = \sum_{i=1}^{n} p_{ri} \tag{4}$$

where $P_r$denotes the relative privacy measure of event $E$.

**Definition 8.** The privacy measure of event $E$is defined as the sum of its absolute and relative privacy measures:

$$P = \sum_{i=1}^{n} p_{ai} + \sum_{i=1}^{n} p_{ri} \tag{5}$$

where $P$ denotes the privacy measure of event $E$.

### 2).Absolute and Relative of Privacy in Graph-Structured Events

Based on the definition of the privacy graph $G$, we examine the absolute and relative aspects of privacy in the graph-structured event $E$. Since nodes may occur more than once in $G$, its node collection does not necessarily constitute a partition. The relative aspect of privacy in $G$ is discussed below under two cases:

**First**, retain one instance of a node in the privacy graph $G$and remove its duplicate instances, along with the dashed edges connecting these instances, thereby converting $G$ into a privacy tree. After this conversion, the privacy measure associated with the occurrence of event $E$ is calculated according to the rules for privacy trees. The detailed conversion procedure is presented in Algorithm 2.

**Second**, after duplicate nodes are removed from the privacy graph $G$, the privacy measure of the retained node equals the sum of its original privacy measure and the privacy measures of the removed duplicate nodes.

The conversion algorithm between the privacy graph $G$ and the privacy tree $T$ is presented in **Algorithm 2**.

Algorithm 2: Conversion Algorithm between the Privacy Graph $G$ and the Privacy Tree $T$

```
Input： Privacy Graph $G$
Output： Privacy Tree $T$
Begin
Assign： $G \leftarrow \{E, v\}$， $\exists E_i = E_j$ or $\exists v_i = v_j$
Input { $G$ }。
If ($G != \emptyset$)
  While($i \leq n$){
    $k = i + 1$;
    Compare{($E_i$,$E_k$)| ($v_i$,$v_k$)};
      if (($E_i == E_k$)|( $v_i == v_k$))
        Delete(($E_k$)| ($v_k$));
      else
        $T \leftarrow \{E, v\}$;
    $i++$;
  }while//
If//
Output $T$， $\forall E_i \neq E_j$ or $\forall v_i \neq v_j$
End//
```

Each event $E$ corresponds to either a tree $T$ or a graph. The graph can be converted into a tree using Algorithm 2. After this conversion, the privacy measure of event $E$ can be calculated based on the corresponding tree structure.

## IV QUANTITATIVE ANALYSIS OF PRIVACY

To conduct a finer-grained quantitative analysis of the relative nature of privacy for event E, we present a definition of the privacy tree and a method for calculating the privacy quantity of an event, both based on the tree’s structural characteristics.

### *A. Weights in a Privacy Tree*

**Definition 9. The weight of a node** is defined as the reciprocal of the number of subtrees of its parent node, while the weight of a parent node equals the sum of the weights of its subtree nodes.

Let the $i$th non-leaf node $E_i$ in an $n$-ary weighted privacy tree $T$ have $n_i$ subtrees. The weight of each of its subtree nodes (whether a non-leaf node or a leaf node) is given by:

$$w_i = \frac{1}{n_i} \tag{6}$$

According to Definition 9, the weight of an event in an $n$-ary privacy tree is defined as the sum of the weights of all nodes in the tree, including both non-leaf and leaf nodes.

$$W = \sum_{i=1}^{n} w_i \tag{7}$$

**Definition 10. An $n$-ary weighted privacy tree** is defined as an $n$-ary privacy tree in which event $E$ is assigned a weight $w$, as illustrated in Fig.4.

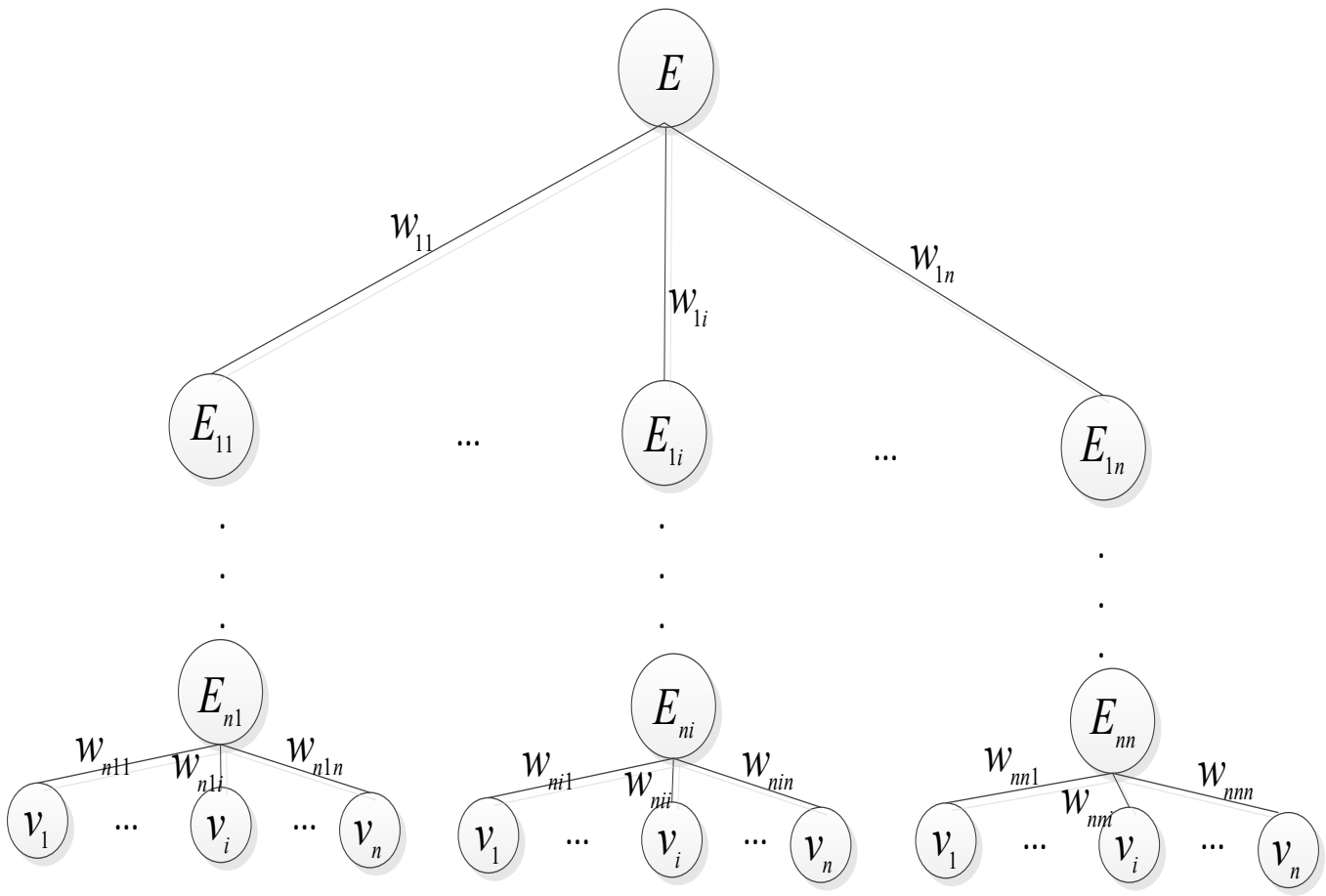

Fig.4. An $n$-ary weighted privacy tree for event $E$

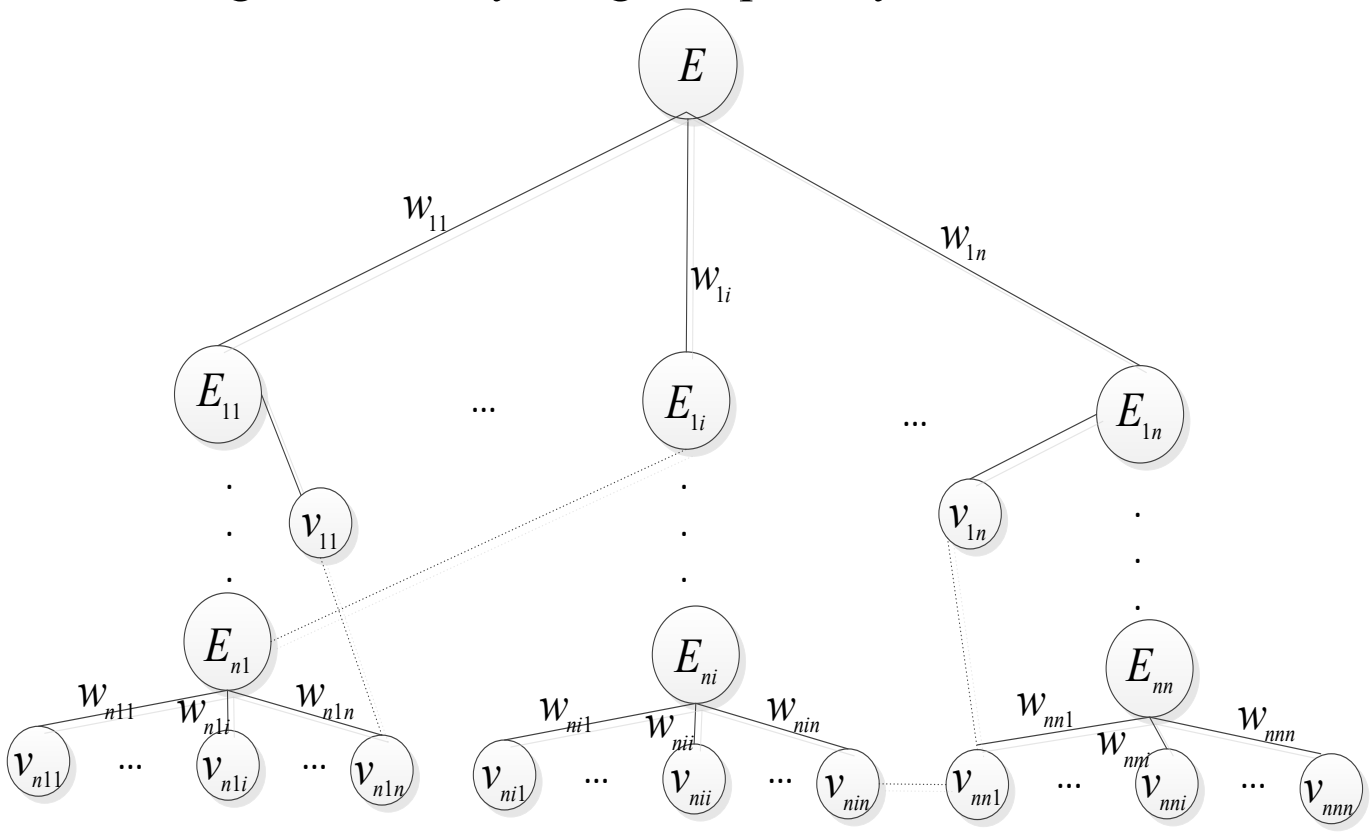

Fig.5. The weighted privacy graph of event $E$

In Fig.5, the subevents $E_{1i}$ and $E_{n1}$ of non-leaf nodes are duplicates; the leaf-node events $E_{11}$ and $v_{n1n}$ are duplicates; and the leaf-node events $v_{1n}$ and $v_{nn1}$ are duplicates. Each pair of duplicate events is connected by a dashed line.

## *B. Quantitative Analysis of Privacy for Weighted Events*

Based on Definition 9, introducing an $n$-ary weighted privacy tree enables a finer-grained characterization of the privacy quantity and privacy leakage value of event $E$. Once this tree is introduced, according to Definition 6 and Equation (1), the absolute privacy quantity of the $i$th leaf node is the absolute value of the base-10 logarithm of the product of that node’s weight and its absolute privacy quantity.

$$p_{ai} = |\lg(w_i \frac{1}{||\theta_i||^{||\eta||}})| = |\lg(\frac{w_i}{||\theta_i||^{||\eta||}})| \tag{8}$$

According to Definition 6 and Equation (4-3), the weighted relative privacy quantity of the $i$th leaf node is the absolute value of the base-10 logarithm of the product of the node’s weight and its relative privacy quantity before weighting.

$$p_{ri} = |\lg(w_i \frac{1}{\aleph_i})| = |\lg(\frac{w_i}{\aleph_i})| \tag{9}$$

Therefore, with the introduction of an $n$-ary weighted privacy tree, the privacy quantity of event $E$ is given by:

$$P_w = \sum_{i=1}^{n} p_{ai} + \sum_{i=1}^{n} p_{ri} = \sum_{i=1}^{n} |\lg(\frac{w_i}{||\theta_i||^{||\eta||}})| + \sum_{i=1}^{n} |\lg(\frac{w_i}{\aleph_i})| \tag{10}$$

When the constituent structure of event $E$ is determined, its privacy quantity is the weighted privacy quantity of the event. From Equations (5) and (10), the relationship between the privacy quantity $P$ of the unweighted tree and the weighted privacy quantity $P_w$ is given by:

$$P_w = wP \tag{11}$$

**Theorem 1.** The privacy quantity decreases as the degree of privacy disclosure increases

According to the definition of the privacy quantity, let $P = \frac{w}{\aleph}$. As the value of $\aleph$ increases, the privacy quantity decreases, and privacy leakage becomes more severe. As $\aleph \to \infty$, $P = \lim\limits_{\aleph \to \infty} \frac{w}{\aleph} = 0$, indicating that the privacy quantity of event $E$ approaches zero.

From Definition 6 and Equation (8), the privacy quantity is $P = \frac{w}{\aleph}$. For this function, for every $\varepsilon > 0$, there exists $N \in \mathbb{N}$ such that whenever $\aleph > N$, $\left|\frac{w}{\aleph} - 0\right| < \varepsilon$. Therefore, $\lim\limits_{\aleph \to \infty} P = \lim\limits_{\aleph \to \infty} \frac{w}{\aleph} = 0$. In this limiting case, the privacy quantity is zero, indicating that all information about event $E$is fully disclosed and shared online, leaving no privacy. In other words, privacy is completely compromised when event $E$ occurs.

**Theorem 2.** If the set of leaf nodes of a privacy tree forms a partition, then the total privacy quantity of the tree equals the sum of the privacy quantities of the leaf nodes across all its subtrees.

Let $S$be the set of all leaf nodes associated with event $E$, with $S = \left\{\{V_i\}, \ldots, \{V_j\}\right\}$. Suppose that $V_i = \{v_1, v_2, \ldots, v_i\}$, $V_j = \{v'_1, v'_2, \ldots, v'_j\}$, $\bigcup_{i,j}^{n}(V_i \cup V_j) = S$, $V_i \cap V_j = \emptyset$.Then $\sum_{i=1}^{n} P_i = \sum_{i=1}^{n} S_i$.

**Poof：**

**Sufficient condition （$\Rightarrow$）**

Since the set of leaf nodes of the privacy tree $T$forms a partition, the following conditions hold:(1) $S$is nonempty, and $\emptyset \in S$;(2) For all $V_i, V_j \in S$, $V_i \cap V_j = \emptyset$; that is, any two elements of $S$are disjoint;(3) $\bigcup_{i,j}^{n}(V_i \cup V_j) = S$.Based on the structure of the privacy tree and the properties of a set partition, the privacy quantity of event $E$equals the sum of the privacy quantities of its subtrees. Here, $p_i$denotes the privacy quantity of the $i$th subtree, and $p_i = \sum_{i=1}^{n} S_i$. Therefore, $P = \sum_{i=1}^{n} p_i = \sum_{i=1}^{n} S_i$.

**Necessary condition ($\Leftarrow$)**

Suppose that the equality $\sum_{i=1}^{n} p_i = \sum_{i=1}^{n} S_i$does not hold. Then one of two cases must occur: (i) $\sum_{i=1}^{n} p_i > \sum_{i=1}^{n} S_i$; or (ii) $\sum_{i=1}^{n} p_i < \sum_{i=1}^{n} S_i$.

**First,** if $\sum_{i=1}^{n} p_i > \sum_{i=1}^{n} S_i$, then $\bigcup_{i,j}^{n}(V_i \cup V_j) > S$ and $V_i \cap V_j \neq \emptyset$. Consequently, the set of leaf nodes of the privacy tree $T$does not form a partition, contradicting the premise. Hence, the assumption cannot hold.

**Second,** if $\sum_{i=1}^{n} p_i < \sum_{i=1}^{n} S_i$, then $\bigcup_{i,j}^{n}(V_i \cup V_j) < S$and $V_i \cap V_j \neq \emptyset$. Consequently, the set of leaf nodes of the privacy tree $T$does not form a partition, contradicting the premise. Hence, the assumption cannot hold.

The first and second cases therefore rule out the assumption, establishing that $\sum_{i=1}^{n} p_i = \sum_{i=1}^{n} S_i$.

## *C.Analysis of Privacy Leakage Values*

Event $E$consists of subevents $E_i$, sub-subevents $E_{ij}$, and leaf events $v_i$, organized in a tree structure. Different types of tree structures, such as general trees, binary trees, balanced binary trees, and optimal binary trees, can be used to calculate the privacy leakage value when event $E$occurs under each structure.

**Definition 13.** The privacy leakage value is defined as the reciprocal of the privacy quantity when event $E$ occurs under different tree structures.

Let $P_\epsilon$denote the privacy leakage value. It is related to the degree of information disclosure $\aleph$and the privacy quantity $P$. The relationship among these three quantities is given by

$$P_\epsilon = \frac{1}{P} \tag{12}$$

The privacy leakage value of event $E$corresponding to the tree is calculated using the tree’s weighted path length formula, $WPL = \sum_{i=1}^{n} \varpi_i \, l_i$. Thus, the privacy leakage value of event $E$is given by:

$$P_{\epsilon i} = \sum_{i=1}^{n} l_i \frac{1}{P_i}, \quad P_\epsilon = \sum_{i=1}^{n} P_{\epsilon i} \tag{13}$$

Here, $\varpi_i$denotes the weight, with $\varpi_i = \frac{1}{P_i}$, and $l_i$ denotes the length.

Based on the method for calculating privacy leakage values, we present an algorithm for computing the privacy leakage value of event $E$, as shown in **Algorithm 3.**

Algorithm 3: Computing the Privacy Leakage Value of Event $E$

```
Input： The subevents $E_i$, sub-subevents $E_{ij}$, and leaf-node events $v_i$of event $E$
Output： The privacy leakage value of event $E$is $P_\epsilon$.
Begin
Assign： $E \leftarrow \{E_1, \ldots, E_i, \ldots, E_n\}$, $v \leftarrow \{v_1, \ldots, v_i, \ldots, v_n\}$
Input($E, v$);
while($i \leq n$)
   if(($v_i == v_j$)| ($E_i == E_j$)){
       Call(Algorithm1)
      Build($G$)
   }Else{
      Build($T$)}
if ($G$){
Call(Algorithm2);
$T \leftarrow G$;}
$i = i + 1$;
```

| |
|---|
| 16}while//<br>17 Call(Algorithm3)<br>18 Computed($\sum_{i=1}^{n} l_i \frac{1}{p_i}$);<br>21 Output($P_\epsilon$);<br>22 End// |

**Theorem 3** Existence of a Privacy Leakage Value

**Poof:**

Event E consists of sub-events $E_i$, sub-sub-events$E_{ij}$, and leaf events $v_i$, organized into a tree or graph structure represented by tree $T$ or graph $G$, respectively.

According to Algorithm 1, when event $E$ has a tree structure $T$, the following holds(i)$\forall e \in E, \exists t \in T$, such that $\forall e \exists t(E(e) \rightarrow T(t))$ holds.When event $E$ has a graph structure $G$ , Algorithm 2 yields the following: (ii) $\forall e \in E, \exists g \in G$ , such that $\forall e \exists g(E(e) \rightarrow G(g))$ holds; and (iii) $\forall g \in G, \exists t \in T$, such that $\forall g \exists t(G(g) \rightarrow T(t))$ holds.By applying the rule of hypothetical syllogism to (ii) and(iii), we obtain (i): $\forall e \in E, \exists t \in T$, such that $\forall e \exists t(E(e) \rightarrow T(t))$ holds.

From data structure theory, we have (iv): $\forall t \in T, \exists t_\epsilon \in T$, such that $\forall t \exists t_\epsilon\left(T(t) \rightarrow T(t_\epsilon)\right)$holds. Applying the rule of hypothetical syllogism to (i) and (iv) then yields(v): $\forall e \in E, \exists t_\epsilon \in T$, such that$\forall e \exists t_\epsilon\left(E(e) \rightarrow T(t_\epsilon)\right)$ holds. Therefore, each event $E$ has a corresponding optimal tree, which in turn is associated with the maximum amount of privacy and the minimum privacy leakage value for *E*.

# V EXPERIMENTS

This study uses two events in China as experimental cases: cash withdrawal from a bank ATM (hereafter referred to as the “bank withdrawal event”) and a hospital outpatient visit (hereafter referred to as the “outpatient visit event”). Empirical analyses are conducted for both events to validate their privacy quantities and privacy leakage values under different compositional structures. More than 60 items of information related to these two events were collected for the experiments. The experiments were conducted on a system running Windows 11, equipped with a Core Ultra 7 processor and 64 GB of RAM. Google, Bing, and Yahoo were used as search engines.

## *A. Privacy Tree for the Bank Withdrawal Event*

### 1).Construction of the Privacy Tree

The bank withdrawal event comprises two sub-events: bank card information and the withdrawal password. The bank card information sub-event further comprises sub-events represented by leaf nodes, including the card number, expiration date, card issuer identifier, and currency type. The privacy tree is shown in Fig.6.

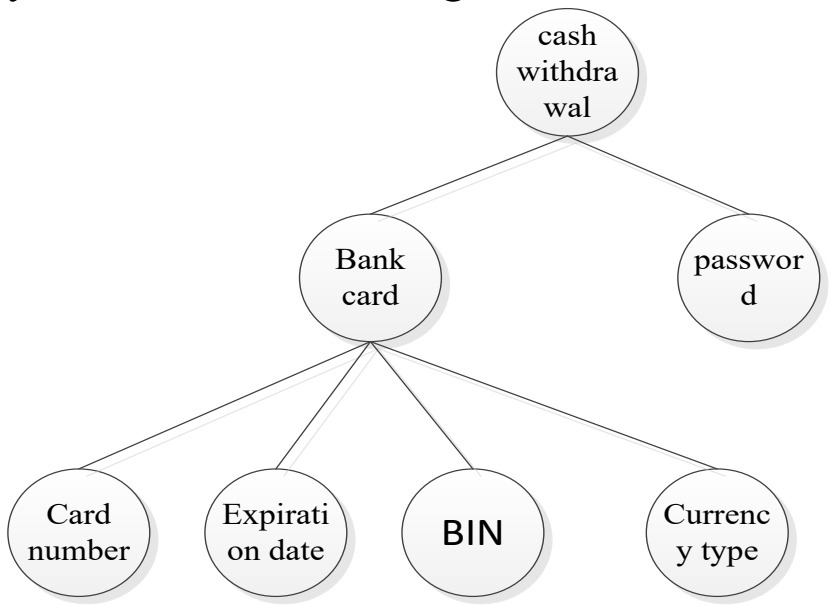

Fig .6. Tree Structure Representing the Composition of the Bank Withdrawal Event

### 2). Collection of Leaf Node Information

a)Using three major search engines—Google, Bing, and Yahoo—this study searched for the information associated with each leaf node and calculated its degree of public exposure $\aleph$ in public online settings. The results are shown in Table 1.

Table 1 Degree of Public Exposure $\aleph$ of Leaf Nodes in the Bank Withdrawal Event in Public Online Settings

| Leafnode name | Google | Bing | Yahoo | $\aleph_i$ |
|---|---|---|---|---|
| Card umber | 0 | 0 | 0 | 0 |
| Expiration date | 15600 | 6830000 | 995 | 6846595 |
| BIN | 1 | 881 | 5 | 887 |
| Currency type | 15300000 | 269000 | 296000 | 15865000 |
| Password | 0 | 0 | 0 | 0 |

b) The privacy quantity of bank withdrawal event E is calculated using the degrees of public exposure of the leaf nodes reported in Table 1 and Equations (1), (3), and (5). The results are presented in Table 2.

Table 2. Privacy Quantity of Bank Withdrawal Event E When No Weights Are Assigned

| Leafnode name | $\aleph_i$ | $\lvert\lvert\theta_i$ | $\lvert\lvert\eta_i\rvert\rvert$ | $P_{ai}$ | $P_{ri}$ | $P_i$ |
|---|---|---|---|---|---|---|
| Card umber | 0 | 10 | 19 | 19 | 0 | 19.0000 |
| Expiration date | 6846595 | 10 | 6 | 6 | 6.8355 | 12.8355 |
| BIN | 887 | 10 | 6 | 6 | 2.9479 | 8.9479 |
| Currency type | 15865000 | 180 | 1 | 2.255 | 7.2004 | 9.4557 |
| Password | 0 | 10 | 6 | 6 | 0 | 6.0000 |

As shown in Table 2, the privacy quantity ($P_i$) of event E is related to its degree of public exposure ($\aleph_i$), absolute privacy ($P_{ai}$), and relative privacy ($P_{ri}$). Once the compositional tree structure of event $E$ is fixed, its privacy quantity is related to the weights ($w_i$) of its leaf-node events. We next calculate the privacy quantity and privacy leakage value of bank withdrawal event $E$ under each of four compositional tree structures: a 4-ary tree, a binary tree, a balanced binary tree, and an optimal binary tree.

### 3)Privacy Quantity and Privacy Leakage Value of Bank Withdrawal Event E

Table 3 presents the privacy quantity and privacy leakage value of bank withdrawal event E under different compositional tree structures.

Table 3. Privacy Quantity and Privacy Leakage Value of Bank Withdrawal Event E under Different Compositional Tree Structures

| Compositional Structure of Event E | $\boldsymbol{P_{wi}}$ | $P_{\epsilon i}$ |
|---|---|---|
| 4-ary tree | 62.8618 | 0.7537 |
| Binary tree | 59.2494 | 1.5442 |
| Balanced binary tree | 61.0556 | 0.9548 |
| Optimal binary tree | 63.0566 | 1.0923 |

Here,$\boldsymbol{P_{wi}}$ denotes the privacy quantity of the $i$th leaf node, and $P_{\epsilon i}$ denotes its privacy leakage value.

As shown in Table 3, the sub-events, sub-sub-events, and leaf-node events of bank withdrawal event $E$ have different privacy quantities and privacy leakage values under different compositional tree structures. To clarify the relationship between the event’s privacy quantity and privacy leakage value and assess its privacy leakage risk, variations in these two measures are plotted in a line chart, as shown in Figure 7.

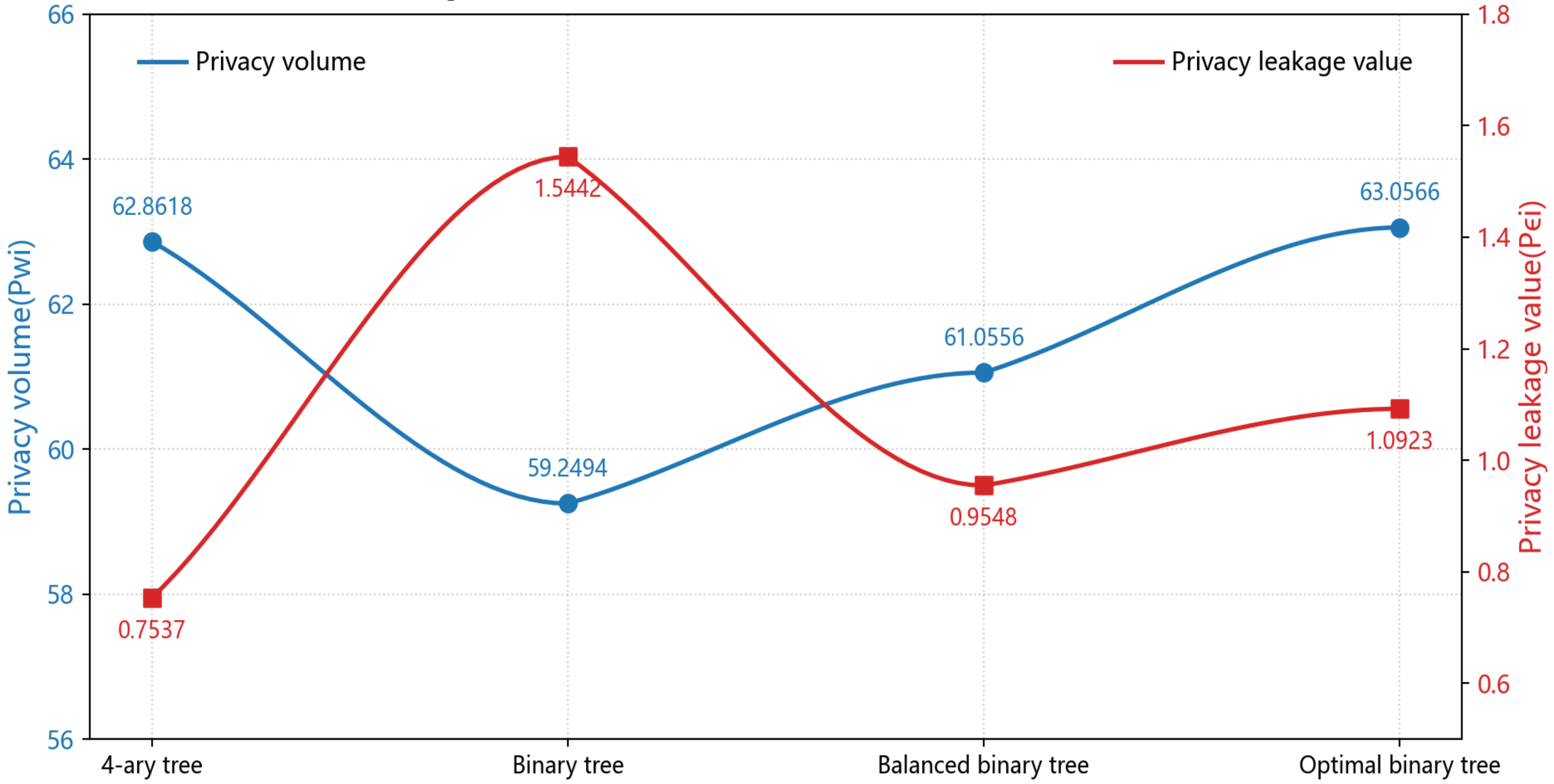

Figure 7. Variations in Privacy Quantity and Privacy Leakage Value of Bank Withdrawal Event E

The variations in the privacy quantity and privacy leakage value of bank withdrawal event E shown in Figure 7 indicate that the optimal binary tree has the smallest weighted path length (and thus the smallest privacy quantity). However, its privacy leakage value is not the largest, which is not entirely consistent with the conventional view that “a smaller privacy quantity should correspond to a larger privacy leakage value.” This discrepancy arises because incorporating weights into the analysis of bank withdrawal event E provides a more fine-grained representation of its privacy leakage risk. Accordingly, the privacy leakage value when bank withdrawal event E occurs is 1.0923, which can serve as an indicator for assessing the event’s privacy leakage risk.

## *B. Privacy Graph of the Outpatient Visit Event E*

### **1).Construction of the Privacy Graph**

Taking an outpatient visit event in China as an example, we analyze the amount of privacy leakage in the privacy graph constructed for this event. The outpatient visit event comprises sub-events such as “registration,” “outpatient consultation,” “payment,” and “doctor.” These sub-events are further decomposed into their respective sub-events, ultimately reaching leaf events. The privacy graph constructed for the outpatient visit event is shown in Figure 8.

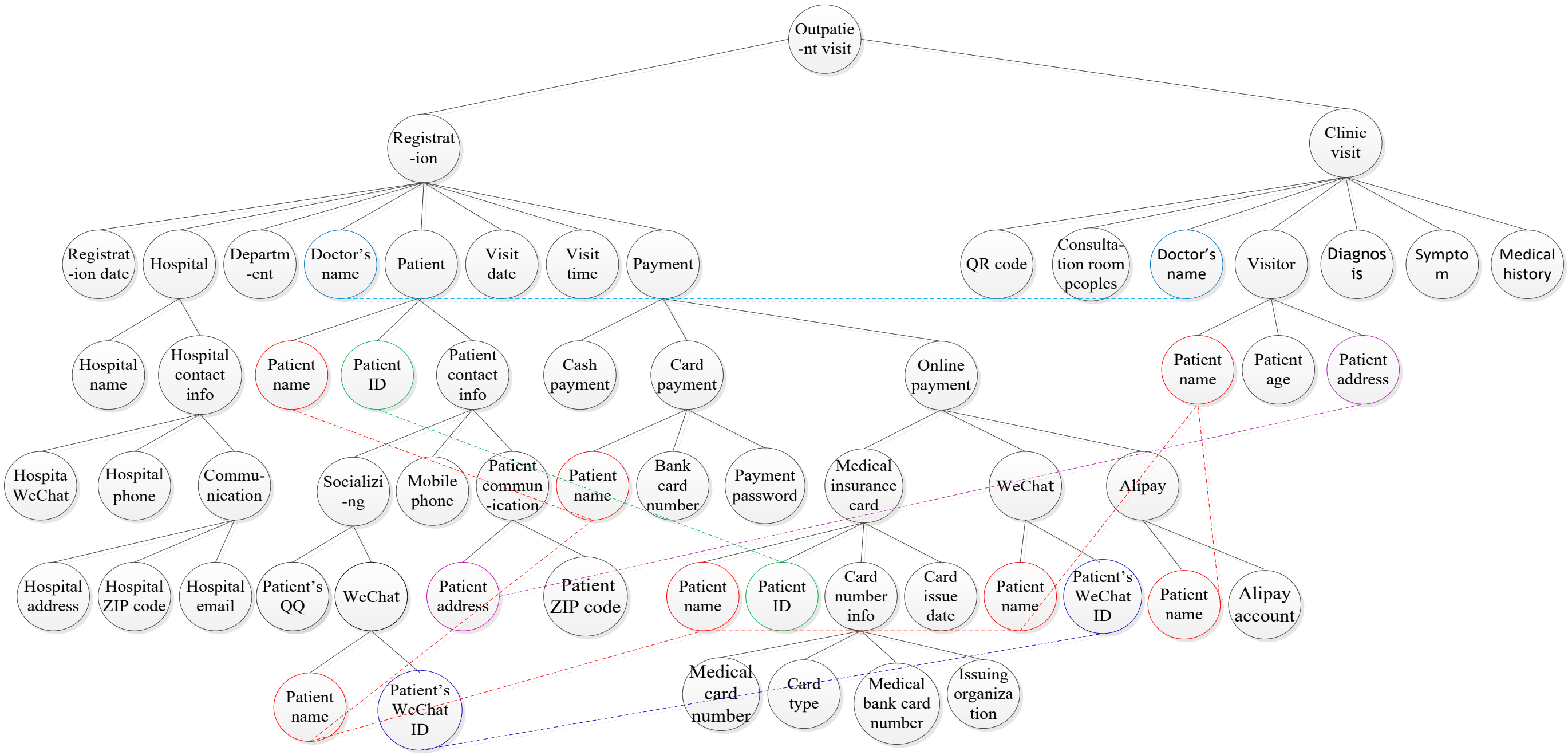

Fig.8.Privacy graph of the outpatient visit event

In Figure 8, some leaf nodes are enclosed in circles of the same color, indicating that they are duplicate nodes. Connecting these duplicate leaf nodes with dashed lines forms the privacy graph of the “outpatient visit event.” Applying Algorithm 2 yields the privacy tree of the outpatient visit event, as shown in Figure 9.

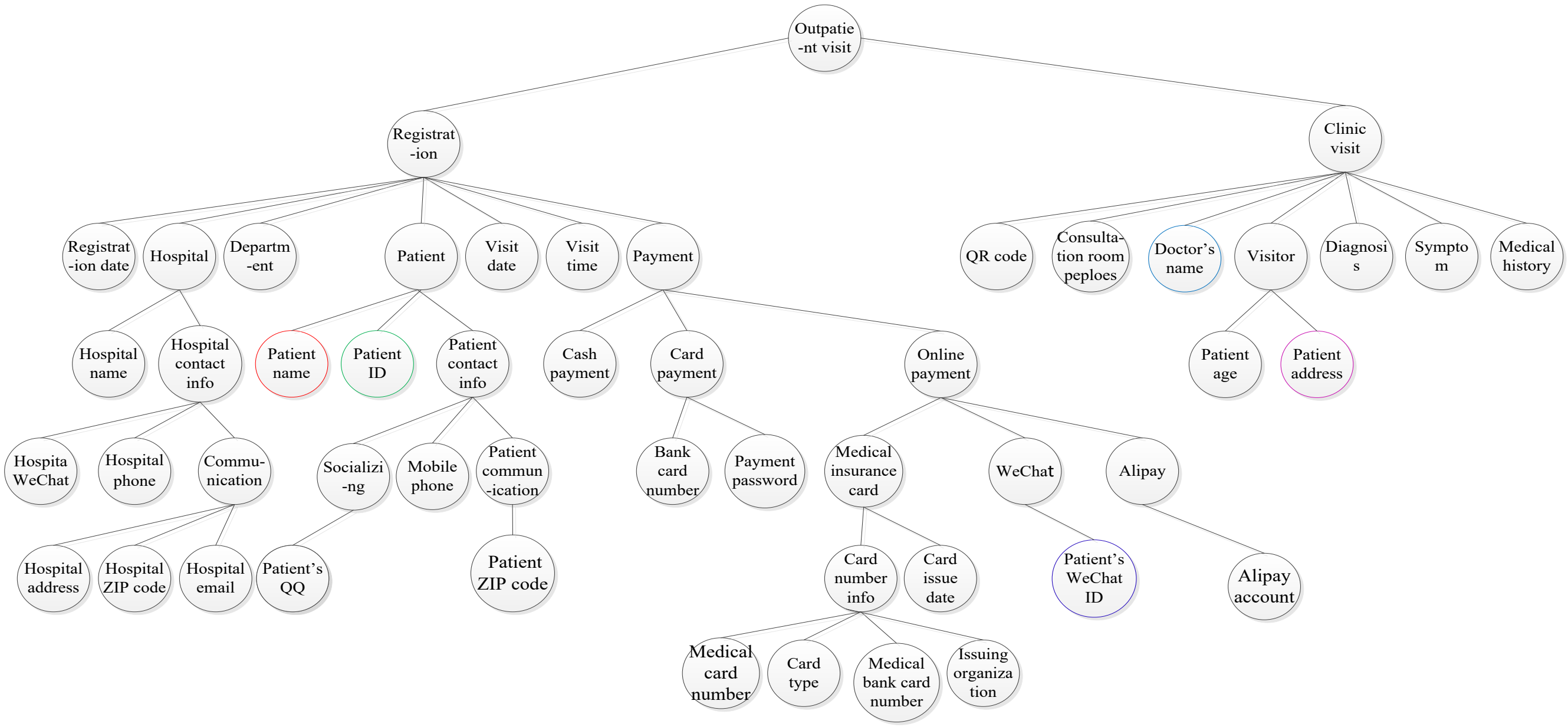

Figure 9. Composition tree structure of the outpatient visit event $E$

### **2).Information Collection for Leaf Nodes**

a)Using three major search engines (Google, Bing, and Yahoo), we searched for the information associated with each leaf node and quantified its degree of public availability $\aleph$ on the public web, as shown in Table 4.

Table 4. Degree of public availability $\aleph$ of each leaf node of the outpatient visit event in public settings

| Leaf Node Name | Google | Bing | Yahoo | $\aleph_i$ |
|---|---|---|---|---|
| Registration date | 22,600 | 6,800,000 | 6,780,000 | 13,602,600 |
| Hospital name | 101,000 | 9,620,000 | 9,720,000 | 19,441,000 |
| Hospital WeChat | 3,780 | 6,180,000 | 6,270,000 | 12,453,780 |
| Hospital phone | 13,100 | 336,000 | 422,000 | 771,100 |
| Hospital address | 17,600 | 1,180,000 | 1,180,000 | 2,377,600 |
| Hospital ZIP code | 4,480 | 952,000 | 1,150,000 | 2,106,480 |
| Hospital email | 4 | 7 | 7 | 18 |
| Department | 1120000 | 569,000 | 569,000 | 2,258,000 |
| Patient name | 199 | 150,000 | 150,000 | 300,199 |
| Patient ID | 0 | 0 | 0 | 0 |
| Patient’s QQ | 0 | 0 | 1 | 1 |
| Mobile phone | 0 | 2 | 2 | 4 |
| Patient ZIP code | 1,440 | 147,000 | 322,000 | 470,440 |
| Visit date | 41,100 | 5,990,000 | 2,560,000 | 8,591,100 |
| Visit time | 923 | 2,630 | 2,880 | 6433 |
| Cash payment | 56,600 | 4,430,000 | 4,590,000 | 9,076,600 |
| Bank card number | 0 | 0 | 0 | 0 |
| Payment password | 7 | 10,400 | 35,600 | 46,007 |
| Medical card number | 0 | 0 | 0 | 0 |
| Card type | 831,000 | 826,000 | 831,000 | 2,488,000 |
| Medical bank card number | 0 | 0 | 0 | 0 |
| Issuing organization | 114,000 | 1,200,000 | 1,300,000 | 2,614,000 |
| Card issue date | 2,910 | 8,040,000 | 13,200,000 | 21242910 |
| Patient’s WeChat ID | 0 | 0 | 0 | 0 |
| Alipay account | 0 | 1 | 1 | 2 |
| QR code | 0 | 8 | 2530 | 2,538 |
| Consultation room peoples | 3 | 3 | 3 | 9 |
| Doctor’s name | 316 | 6,280 | 210,000 | 216,596 |
| Patient age | 7,490,000 | 368,000 | 395,000 | 8,253,000 |
| Patient address | 2 | 1,700,000 | 1,660,000 | 1,700,002 |
| Diagnosis | 2,500 | 829,000 | 261,000 | 1092500 |
| Symptom | 2 | 0 | 1 | 3 |
| Medical history | 397,000 | 329,000 | 301,000 | 1,027,000 |

b)Using the degree of public availability of each leaf node, the privacy quantity calculation formulas in Equations (1), (3), and (5), and the data in Table 1, we calculate the privacy quantity of the outpatient visit event E without assigning weights. The results are shown in Table 5.

Table 5. Privacy quantity of the outpatient visit event E without assigned weights

| Leaf Node Name | $\aleph_i$ | $\lvert\lvert\theta_i\rvert\rvert$ | $\lvert\lvert\eta_i\rvert\rvert$ | $P_{ai}$ | $P_{ri}$ | $P_i$ |
|---|---|---|---|---|---|---|
| Registration date | 13,602,600 | 10 | 8 | 8 | 7.1336 | 15.133 |
| Hospital name | 19,441,000 | 0 | 0 | 0 | 7.2887 | 7.2887 |
| Hospital WeChat | 12,453,780 | 0 | 0 | 0 | 7.0953 | 7.0953 |
| Hospital phone | 771,100 | 10 | 12 | 12 | 5.8871 | 17.887 |
| Hospital address | 2,377,600 | 0 | 0 | 0 | 6.3761 | 6.3761 |
| Hospital ZIP code | 2,106,480 | 10 | 5 | 5 | 6.3236 | 11.323 |
| Hospital email | 18 | 0 | 0 | 0 | 1.2553 | 1.2553 |
| Department | 2,258,000 | 0 | 0 | 0 | 6.3537 | 6.3537 |
| Patient name | 300,199 | 0 | 0 | 0 | 5.4774 | 5.4774 |
| Patient ID | 0 | 10 | 18 | 18 | 0.0000 | 18.000 |
| Patient’s QQ | 1 | 10 | 9 | 9 | 0.0000 | 9.0000 |
| Mobile phone | 4 | 10 | 11 | 11 | 0.6021 | 11.602 |
| Patient ZIP code | 470,440 | 10 | 6 | 6 | 5.6725 | 11.672 |
| Visit date | 8,591,100 | 10 | 8 | 8 | 6.9340 | 14.934 |
| Visit time | 6433 | 1440 | 1 | 3.15 | 3.8084 | 6.9668 |
| Cash payment | 9,076,600 | 10 | 3 | 3 | 6.9579 | 9.9579 |
| Bank card number | 0 | 10 | 19 | 19 | 0.0000 | 19.000 |
| Payment password | 46,007 | 10 | 6 | 6 | 4.6628 | 10.662 |
| Medical card number | 0 | $54^{-3} * 10^{-4}$ | 1 | 7.46 | 0.0000 | 7.4648 |
| Card type | 2,488,000 | 3 | 1 | 0.47 | 6.3959 | 6.8730 |
| Medical bank card number | 0 | 10 | 19 | 19 | 0.0000 | 19.000 |
| Issuing organization | 2,614,000 | 4000 | 1 | 3.60 | 6.4173 | 10.019 |
| Card issue date | 21242910 | 10 | 6 | 6 | 7.3272 | 13.327 |
| Patient’s WeChat ID | 0 | $54^{-5} * 10^{-6}$ | 1 | 14.6 | 0.0000 | 14.662 |
| Alipay account | 2 | 10 | 11 | 11 | 0.3010 | 11.301 |
| QR code | 2,538 | 10 | 9 | 9 | 3.4045 | 12.404 |
| Consultation room peoples | 9 | 0 | 0 | 0 | 0.9542 | 0.9542 |
| Doctor’s name | 216,596 | 0 | 0 | 0 | 5.3357 | 5.3357 |
| Patient age | 8,253,000 | 10 | 2 | 2 | 6.9166 | 8.9166 |
| Patient address | 1,700,002 | 0 | 0 | 0 | 6.2304 | 6.2304 |
| Diagnosis | 1092500 | 0 | 0 | 0 | 6.0384 | 6.0384 |
| Symptom | 3 | 0 | 0 | 0 | 0.4771 | 0.4771 |
| Medical history | 397,000 | 0 | 0 | 0 | 5.5988 | 5.5988 |

Table 5 indicates that the general privacy quantity of event $E$ is related to its degree of public availability, absolute privacy, and relative privacy. Once the composition tree structure of event $E$ is specified, this quantity also depends on the weights assigned to the leaf-node events. The following discussion examines the weighted privacy quantity and privacy leakage value of the outpatient visit event $E$ under different composition tree structures (a 7-ary tree, a binary tree, a balanced binary tree, and an optimal binary tree).

### 3).Privacy Quantity and Privacy Leakage Value of the Outpatient Visit Event E

Table 6 presents the privacy quantity and privacy leakage value of the outpatient visit event E under different composition tree structures.

Table 6. Privacy quantity and privacy leakage value of the outpatient visit event E under different composition tree structures

| Compositional Structure of Event E | $P_{wi}$ | $P_{\epsilon i}$ |
|---|---|---|
| 7-ary tree | 459.7048 | 9.9715 |
| Binary tree | 385.3533 | 32.8783 |
| balanced binary tree | 405.8055 | 14.7988 |
| optimal binary tree | 426.8656 | 16.523 |

Here,$\boldsymbol{P_{wi}}$ denotes the privacy quantity of the $i$-th leaf node, and $P_{\epsilon i}$ denotes its privacy leakage value.

Table 6 shows that the privacy quantities and privacy leakage values of the sub-events, sub-sub-events, and leaf-node events of the outpatient visit event E vary across composition tree structures. To clarify the relationship between the privacy quantity and privacy leakage value of the outpatient visit event E and to analyze its privacy leakage risk, Figure 10 presents a line chart of these two measures.

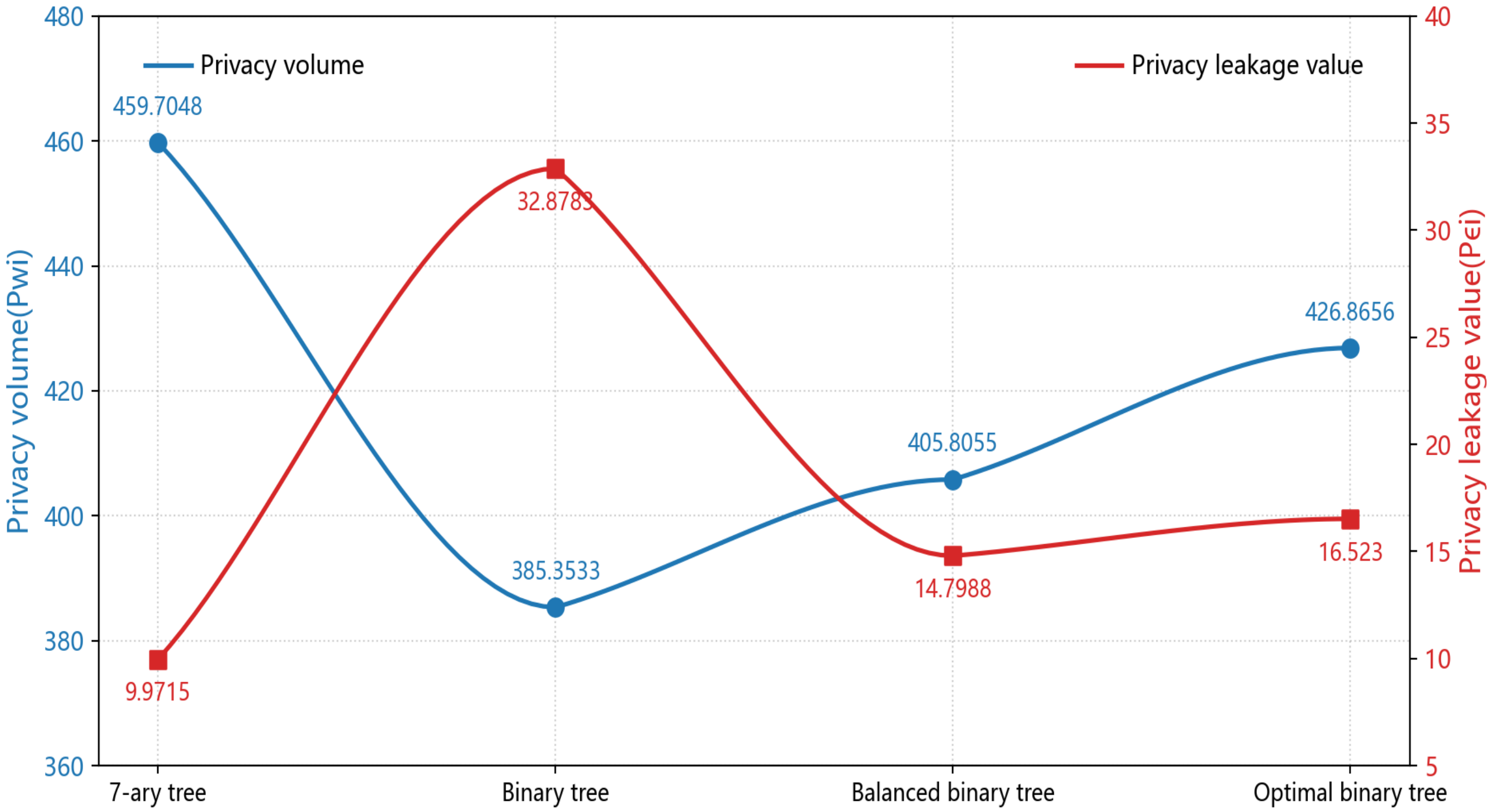

Figure 10. Variations in the privacy quantity and privacy leakage value of the outpatient visit event E

The variations in the privacy quantity and privacy leakage value of the outpatient visit event E shown in Figure 10 indicate that the optimal binary tree has the minimum weighted path length (and thus the minimum privacy quantity), but not the maximum privacy leakage value. This result does not strictly conform to the conventional view that “the smaller the privacy quantity, the greater the privacy leakage value should be.” This discrepancy arises from the introduction of weights into the analysis of the outpatient visit event E, enabling a more fine-grained assessment of its privacy leakage risk. Therefore, when the outpatient visit event E occurs, its privacy leakage value is 9.9715, which can serve as an indicator for assessing the event’s privacy leakage risk.

## VI DISCUSSION

As shown in Tables 3 and 6 and Figures 7 and 10, a larger privacy quantity for an event is generally associated with a smaller privacy leakage value. This trend is consistent with the patterns of privacy leakage risk observed when events occur in the real world. An event can be represented by different tree structures, including general n-ary trees (4-ary and 7-ary trees in this study), binary trees, balanced binary trees, and optimal binary trees. According to Theorem 3, the privacy risk of an event always corresponds to an optimal tree.

For example, for the bank withdrawal event, the 4-ary tree has a privacy quantity of 62.8618 and a privacy leakage value of 0.7537, whereas the optimal binary tree has a privacy quantity of 63.0566 and a privacy leakage value of 1.0923. The privacy quantities of the two trees differ by only 0.1948, while their privacy leakage values differ by 0.3386. Therefore, the 4-ary tree is the optimal tree for representing the bank withdrawal event, as it minimizes the privacy leakage risk when the event occurs. For the outpatient medical consultation event, the 7-ary tree has a privacy quantity of 459.7048 and a privacy leakage value of 9.9715. Among all the tree structures considered for this event, it has the largest privacy quantity and the smallest privacy leakage value. Therefore, the 7-ary tree is the optimal tree for representing the outpatient medical consultation event, as it minimizes the privacy leakage risk when the event occurs.

As shown in Tables 3 and 6, the outpatient medical consultation event has approximately seven times as many leaf event nodes as the bank withdrawal event. Its privacy quantity is also approximately seven times that of the bank withdrawal event, whereas its privacy leakage value is more than 14 times as large. These results suggest that events with more leaf nodes tend to have both larger privacy quantities and higher privacy leakage values, consistent with real-world observations.

An event composition structure represented by an optimal binary tree contains some empty non-leaf nodes, a feature that constitutes one of the novel aspects of this study. When the optimal tree for an event is an optimal binary tree, these empty non-leaf nodes can represent new sub-events or sub-sub-events and thus be used to reconstruct the event’s composition structure. Specifically, the event’s sub-events and sub-sub-events are restructured according to the optimal binary tree to ensure that the privacy leakage risk is minimized when the event occurs. This reconstruction is illustrated in Figures 11 and 12.

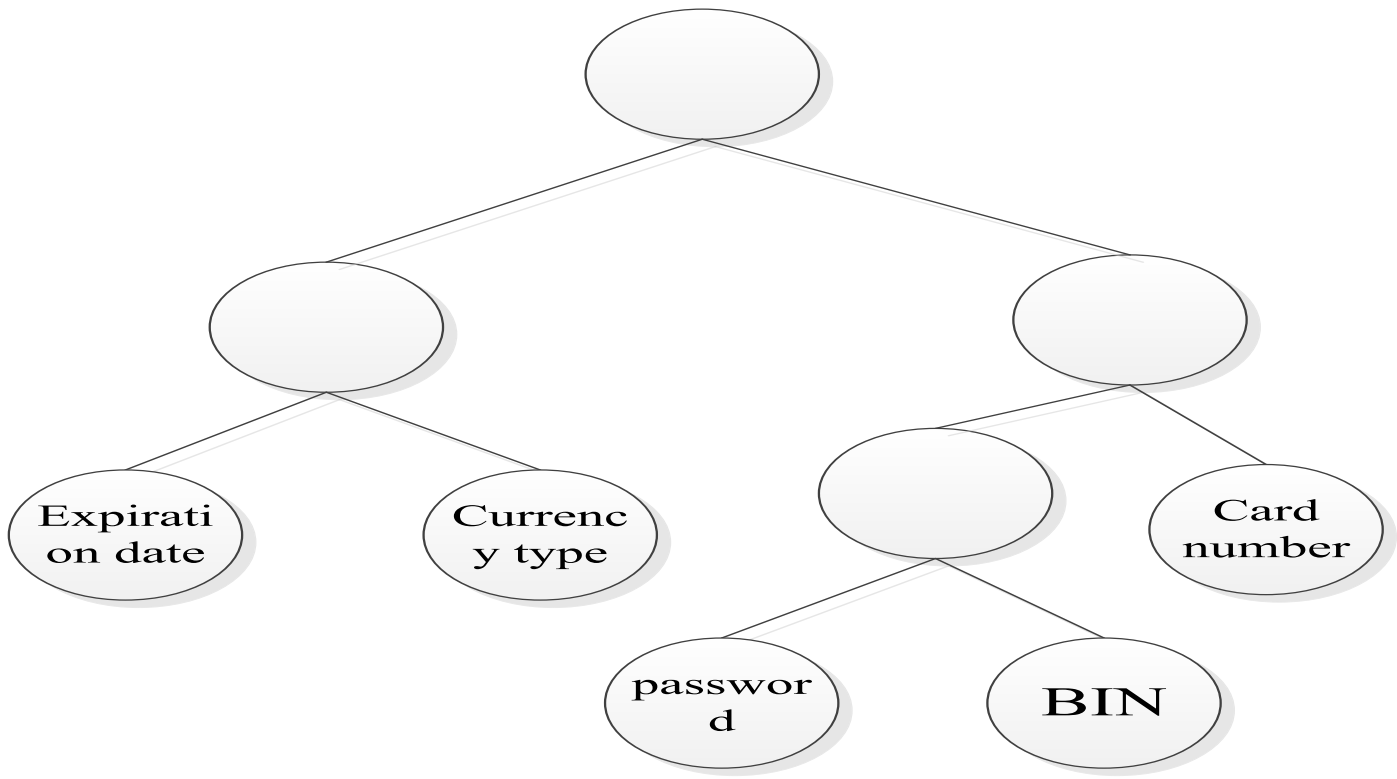

Figure 11. Optimal binary tree structure for the bank withdrawal event

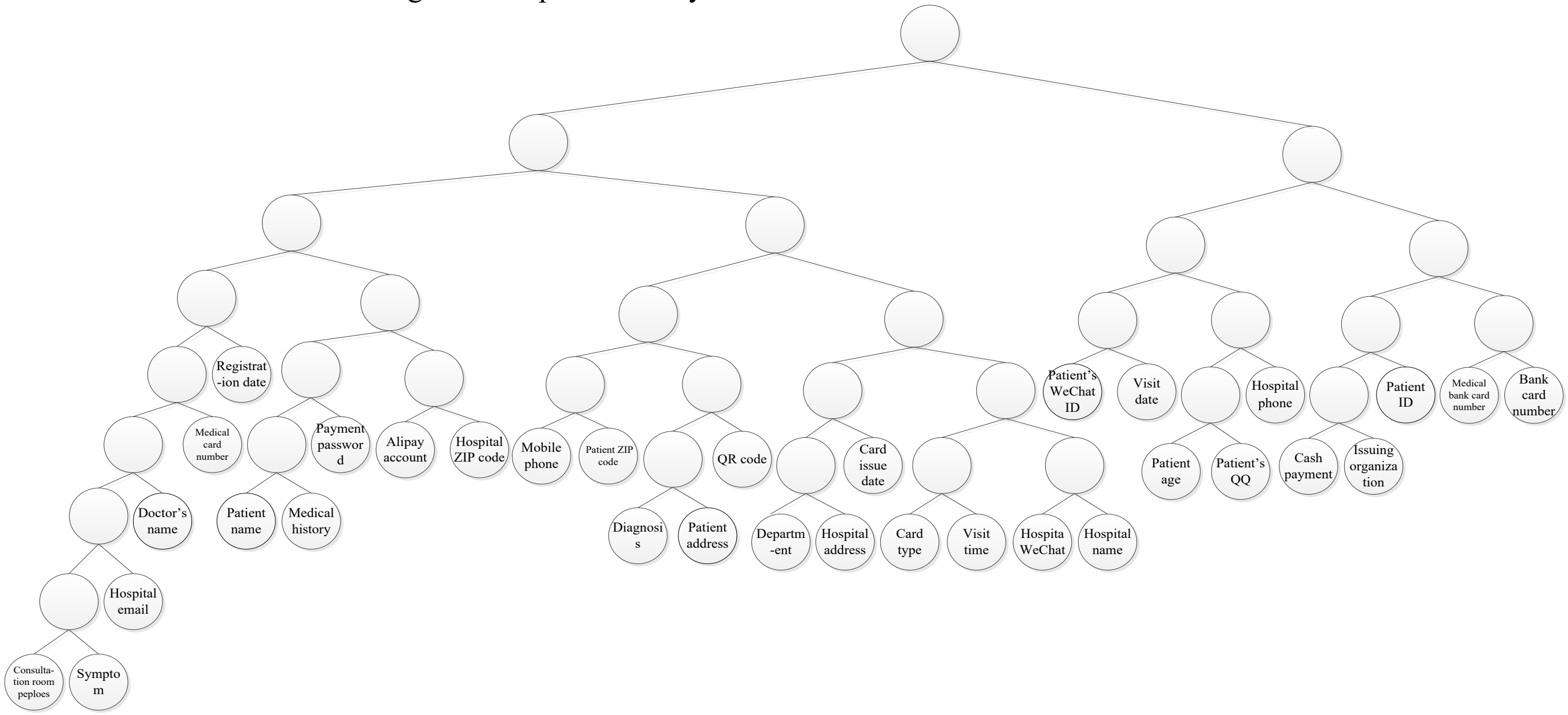

Figure 12. Optimal privacy tree structure for the outpatient medical consultation event

In contemporary settings, events often occur collaboratively or in combination, whereas traditional privacy quantification methods based on probabilistic approaches have difficulty quantifying privacy and assessing privacy leakage risks at a fine-grained level when such events occur. Table 7 compares the functionalities of OptEvent with those of other methods. The symbol √ indicates that a functionality is supported, while the symbol × indicates that it is not supported.

Table 7. Comparison of functionalities between OptEvent and classical privacy quantification methods

| Quantification method | Privacy quantification for composite events | Assessment of privacy leakage values for composite events | Dynamic privacy delineation | Balancing data sharing and privacy leakage | Rigorous mathematical proofs |
| --- | --- | --- | --- | --- | --- |
| Differential privacy | × | × | × | √ | √ |
| Min-entropy | × | × | × | × | √ |
| Entropy weighting | × | × | × | × | √ |
| OptEvent | √ | √ | √ | √ | √ |

Drawing on the relative and absolute perspectives on privacy, this study analyzes the privacy quantities and privacy leakage values of events and identifies the optimal trees for their composition structures. The results reveal two findings: the optimal tree is not necessarily an optimal binary tree, and both the privacy quantity and the privacy leakage value are positively correlated with the number of leaf nodes in the event’s tree structure.

## VII Conclusions and Future Work

Investigating the relative and absolute aspects of privacy in event information enables the clear and dynamic determination of an event’s privacy quantity and privacy leakage value. This, in turn, supports the dynamic assessment of privacy leakage risk when the event occurs, helping to safeguard privacy in fields such as artificial intelligence and embodied cognition. Based on these relative and absolute characteristics of privacy, this study introduces tree structures and presents definitions of privacy relativity, privacy absoluteness, privacy quantity, privacy leakage value, and privacy trees, together with associated theorems, algorithms, and computational formulas. These are used to quantify the privacy quantities and privacy leakage values of events, thereby enabling the dynamic assessment of their privacy leakage risks.

This study obtains relevant information through the search engines Google, Bing, and Yahoo and conducts case analyses of two common types of events occurring in China: bank withdrawals and outpatient medical consultations. For each event, the privacy quantity and privacy leakage value are calculated under different composition structures. By comparing these values across the different structures for each event, the study identifies the 4-ary tree and the 7-ary tree as the optimal trees for representing the composition structures of the bank withdrawal event and the outpatient medical consultation event, respectively, thereby enabling the dynamic assessment of privacy leakage risks for these two events.

Future research will focus on developing new computational paradigms for event privacy, devising new methods for privacy quantification and analysis, and improving the comprehensiveness of data collection in complex environments to further validate and refine the model’s parameter framework. It will also seek to develop new methods for dynamically assessing privacy leakage risks when events occur in complex environments involving artificial intelligence, embodied intelligence, and quantum technologies, among others.